\documentclass[11pt,a4paper]{article}

\usepackage[margin=27mm,headheight=14pt]{geometry}
\usepackage{amsmath,amssymb,amsthm,mathtools,bm}
\usepackage[T1]{fontenc}
\usepackage{lmodern}
\usepackage{microtype}
\usepackage{booktabs,longtable,array,tabularx,calc,multirow}
\usepackage{enumitem}
\usepackage{graphicx}
\usepackage{tikz}
\usetikzlibrary{arrows.meta,positioning}
\usepackage{xcolor}
\usepackage[unicode,hidelinks]{hyperref}
\newcommand{\proofsource}[2]{\href{https://github.com/EternalYMZ/Optimal-mean-comparisons-in-Shellsort/blob/7d131c7d3f1f51ff13045df423591004fc5737e7/#1}{#2}}
\setlist{itemsep=2pt,topsep=5pt,parsep=0pt,leftmargin=*}
\numberwithin{equation}{section}
\allowdisplaybreaks[1]

\theoremstyle{plain}
\newtheorem{theorem}{Theorem}[section]
\newtheorem{lemma}[theorem]{Lemma}
\newtheorem{proposition}[theorem]{Proposition}
\newtheorem{corollary}[theorem]{Corollary}
\theoremstyle{definition}

\theoremstyle{remark}

\hypersetup{hypertexnames=false,pdftitle={Spectral Contraction for Shellsort with Restricted Gaps},pdfauthor={Miaozhen Yu}}

\begin{document}
\title{Spectral Contraction for Shellsort\\with Restricted Gaps}
\author{Miaozhen Yu\\[0.35em]
\small East China University of Science and Technology, Shanghai, China\\
\small\href{mailto:23011182@mail.ecust.edu.cn}{23011182@mail.ecust.edu.cn}\\
\small ORCID: \href{https://orcid.org/0009-0005-8705-1146}{0009-0005-8705-1146}}
\date{November 26, 2026}
\maketitle
\begin{abstract}
For every eventually periodic set of permitted nonfinal gaps, we determine
the order of the minimum mean number of Shellsort comparisons. We also
determine its leading coefficient in several cases. The gap table is
fixed before the input is drawn uniformly and ends in gap $1$. For a nonempty tail of period $q$, let $d$ be
the gcd of $q$ and its allowed residues. The optimal mean is
$\Theta(n\log n)$ for $d=1$ and $\Theta(n^{3/2})$ for $d>1$. For $d=2$
the largest allowed odd gap $h$, including $1$, gives the exact
coefficient $\sqrt{\pi/128}/h$. For a finite catalogue, let $B$ be the largest gap, counting the
compulsory gap $1$. The minimum mean is $n^2/(4B)+O_B(n^{3/2})$. A spectral estimate for
a word of chain sorts yields schedules on the residue classes. An
inversion transfer lemma gives the cost of each divisor change. A
matching lower bound gives the exact coefficient for nested divisor
exceptions. Sharpness of the upper bound for general mixed exceptions
remains open.
When $d=1$, prefixes of one random schedule give approximate rankings
at every prescribed accuracy.
The unrestricted mean order also follows from concurrent work of Du
and Wan. Lean verifies this order and the pointwise parity lower bound.
\end{abstract}

\section{Introduction}\label{sec:introduction}

A legal Shellsort table $n>h_1>\cdots>h_p=1$ sorts positions modulo each
gap by linear insertion. Write $S_h$ for a pass. The table is chosen
before reading the input. Given
permitted nonfinal gaps $\mathcal A\subseteq\{2,3,\ldots\}$, let
$m_n(\mathcal A)$ be the least mean number of key comparisons on a
uniform permutation, including unsuccessful stopping comparisons.
Suppose that above a fixed cutoff the allowed residues modulo $q$ form
a set $R$. For $R\ne\varnothing$ write $d=\gcd(q,\{r:r\in R\})$.

\begin{theorem}[Periodic gap restrictions]\label{thm:catalogue}
Put $c_d=\sqrt\pi(d-1)/(8\sqrt d)$. For each fixed catalogue,
\[
\begin{array}{ll}
\text{Permitted gaps} & m_n(\mathcal A) \\ \hline
 d=1 & \Theta_{\mathcal A}(n\log n)\\
 d=2,\ \text{largest odd gap }h & (c_2/h)n^{3/2}+O_{\mathcal A}(n\log n)\\
 d\ge3,\ d\mid g\text{ for all }g\in\mathcal A
       & c_dn^{3/2}+O_{\mathcal A}(n\log n)\\
 d\ge3,\ \text{some }g\in\mathcal A\text{ with }d\nmid g
       & \Theta_{\mathcal A}(n^{3/2})\\
 R=\varnothing,\ \text{largest gap }B & n^2/(4B)+O_B(n^{3/2}).
\end{array}
\]
The maxima defining $h,B$ include the compulsory gap $1$. Every exact
minimizer eventually uses $h$ in the second case and starts at $B$ in
the last.
\end{theorem}
Adding gap $3$ to the even gaps divides the optimal leading coefficient
by three. In the fourth case \eqref{eq:divisor-suffix} gives a computable
upper coefficient, exact when the exceptions form a chain of divisors
of $d$ (Corollary~\ref{cor:nested-exceptions}). For a primitive example
allow the nonfinal gaps congruent to $30,42,70,$ or $105$ modulo $210$.
Any three such gaps share a prime factor.

\begin{theorem}[One schedule for exact and approximate ranking]\label{thm:resolution}
In the case $d=1$, for every $n\ge2$ there is an input-independent law
on legal $\mathcal A$-tables of $O_{\mathcal A}(\log n)$ passes. For
each $1\le s\le n$ there is a prefix length depending only on $n,s$
and the catalogue. For every fixed input its output $Y$ and comparison
count $C$ satisfy
\[
 \mathbb E Q(Y)\le ns^2,\qquad
 \mathbb E C=O_{\mathcal A}\bigl(n(1+\log(n/s))\bigr),
 \qquad Q(x)=\sum_{i=0}^{n-1}(i-x_i)^2.
\]
Here $x_i$ is the rank at position $i$ and the expectations are over
the table. The complete table sorts exactly. For any specified input
law a single deterministic table gives the same prefix bounds in mean
over that law.
\end{theorem}
The footrule $F(x)=\sum_i|i-x_i|$ satisfies $F(x)\le\sqrt{nQ(x)}$, so
$\mathbb E F(Y)\le\sqrt{n\,\mathbb E Q(Y)}\le ns$ on each fixed input.
Any algorithm attaining this expected footrule error on every input uses
at least $n(\log_2(n/s)-6)$ expected comparisons on some input
\cite[Theorem~2.1]{GSS09}. The prescribed chain sorts attain the same
order as $n/s\to\infty$.

\subsection{A spectral estimate for a word of chain sorts}
Compositions act from right to left. For an anchor word
$g_1>\cdots>g_k\ge1$ put $P=S_{g_k}\cdots S_{g_1}$.
\begin{theorem}[Uniform menu contraction]\label{p4-thm:menu-family}
Fix $M,H,R>0$ and $\varepsilon>0$. There is a constant
$B=B(M,H,R,\varepsilon)$ with the following property.
Let $c\ge1$, $k\ge1$ be integers and $G$ a nonempty finite set of
positive integers satisfying
\[
 |G|\ge c/M,\qquad \max G\le Hc,\qquad g_1\le Rc,\qquad
 \gcd(h,g_1,\ldots,g_k)=1\quad(h\in G).
\]
Then every permutation $x$, of any length, satisfies
\begin{equation}\label{p4-eq:uniform-menu}
 \frac1{|G|}\sum_{h\in G}Q(S_hPx)\le\varepsilon Q(x)+BcF(x).
\end{equation}
\end{theorem}

\paragraph{Weighted menus and an obstruction.}
If a law $\nu$ on admissible gaps $h\le Hc$ has $\max_h\nu(h)\le L/c$,
its support has size between $c/L$ and $Hc$. The weighted mean is at
most $LH$ times the uniform mean, so use $M=L$ and contraction parameter
$\varepsilon/(LH)$. Retaining a fraction $\eta$ of a uniform menu costs
only a factor $1/\eta$ in $M$.

If a prime $p$ divides every anchor, any uniform-in-$n$ bound of the
form \eqref{p4-eq:uniform-menu} must have $\varepsilon\ge\Pr_\nu(p\mid h)$.
For $n=pm$ the state $x_{pj+r}=mr+j$ is fixed whenever $p\mid h$.
The class $r=0$ gives $Q(x)\ge(p-1)^2\sum_{j<m}j^2$, while $F(x)\le n^2$.
Divide by $Q(x)$ and let $m\to\infty$ at fixed $c,p$.

\begin{theorem}[Unrestricted calibration]\label{p4-thm:opt}
For $n\ge2$, let $m_n$ be the attained unrestricted minimum and
$\mu_n(w)$ the uniform mean of table $w$. A legal $w$ of at most
$\lfloor\log_2n\rfloor$ passes satisfies
\begin{equation}\label{p4-eq:main}
 \tfrac12 n\log_2 n\le\log_2(n!)\le m_n\le\mu_n(w)
 \le(1+247\cdot2^{24})n\log_2 n<2^{32}n\log_2 n .
\end{equation}
\end{theorem}
Appendices~\ref{p4-sec:menus}--\ref{p4-sec:distributional-extension}
give the witness, exact sampler and shared-sample selection proof.
\subsection{Proof and relation to earlier work}

Summing over rank thresholds gives a Fourier identity. The anchors
suppress small-denominator modes and the large sieve~\cite{MV73}
controls the rest. The resulting $\mathbb E Q=O(nc^2)$ at scale $c$
pays $O(n)$ comparisons per pass. Yao~\cite{Yao80} and Janson and
Knuth~\cite[\S2 and Lemma 3]{JK97} analyze three passes through
pivot counts. Our estimate averages over gaps at each fixed entrance state.
Other mean bounds depend on the pass count~\cite{JLV00} or gap ratios
\cite{V18}. Hu~\cite{Hu25} studies one sequence empirically.
Sedgewick~\cite{Sedgewick} asks for optimal mean order. Goodrich's
algorithm randomizes region matchings~\cite{Goodrich2011}. Every
deterministic table has worst-case cost
$\Omega(n\log^2n/(\log\log n)^2)$~\cite{PS}.

Du and Wan~\cite{DuWan26} prove the same uniform-average order, fixed-input
random-table expectation and high-probability construction. Their one-pass
identity measures the decrease of $Q$ by weighted inversions in the chains.
Once their fixed anchors exclude long inversions, their path count gives
an intermediate bound of the form $aQ+bsF$~\cite[Lemmas~2.5--2.6]{DuWan26}.
Their scale budgets also imply accuracy bounds at intermediate scales
for unrestricted gaps. Our estimate controls threshold Fourier energy
for an arbitrary anchor word. Its joint gcd condition permits the
periodically restricted constructions of Theorem~\ref{thm:catalogue}.
We developed the original fixed-table and spectral proofs independently
and derived the distributional extension in Appendix~\ref{p4-sec:distributional-extension}
after reading Du and Wan. Other spectral analyses address worst-case lower
bounds. Zang~\cite{Zang26} tracks changes of a complex polynomial under
exchanges. Zhao and Ni~\cite[Appendix B]{ZhaoNi26} use a Fourier character
nearly preserved by a gap prefix to exhibit a difficult input.

\section{States, gap tables, and comparison costs}\label{sec:model}\label{p4-sec:model}

Positions and ranks are numbered from $0$; $P_x(r)$ denotes the position
of rank $r$ in state $x$. Replacing distinct keys by ranks preserves all
comparisons and shifts. A pass $S_h$ uses ordinary linear insertion
sort without a sentinel. Let $M_h(x)$ count successful right shifts and
$C_h(x)$ count key comparisons, including a terminating unsuccessful
comparison when one occurs. Boundary tests are excluded. The chain
inversion count is
\[
 I_h(x)=\#\{(i,j):0\le i<j<n,\ i\equiv j\pmod h,\ x_i>x_j\}.
\]
For a legal table $w=(h_1,\ldots,h_p)\in\mathcal H_n$, put
$x^{(0)}=x$, $x^{(j)}=S_{h_j}x^{(j-1)}$, and
$C_w(x)=\sum_{j=1}^p C_{h_j}(x^{(j-1)})$.
Unless specified otherwise, expectations are over a uniform permutation
$\pi\in S_n$.

The potentials also satisfy
$F(x)=\sum_r|P_x(r)-r|$ and $Q(x)=\sum_r(P_x(r)-r)^2$.
The net movement in chain coordinates is
\begin{equation}\label{p4-eq:potentials}
 F_h(x)=\frac1h\sum_r|P_x(r)-P_{S_hx}(r)|,
 \qquad F_1(x)=F(x).
\end{equation}
For a fixed prefix map $P$ of the sorting process, write
\begin{equation}\label{p4-eq:normalized-potential}
 X(P)=\frac1n\mathbb E_\pi Q(P(\pi)).
\end{equation}
This expectation uses the distribution induced by the actual prefix.
For a sampled table we specify the input and average over the chosen
gaps. Logarithms written $\log_2$ are binary.

\section{Comparison costs and displacement}\label{p1-sec:deterministic}
\label{p4-sec:cost}\label{p4-sec:cost-one}

\begin{proposition}[One-pass cost and transfer]\label{p1-prop:cost}
For every permutation $x$ and positive integer $h$,
\begin{equation}\label{p1-eq:orig-1-1}
\begin{aligned}
 M_h(x)&=I_h(x)\le F_h(x)\le2I_h(x),\\
 I_h(x)&\le C_h(x)\le I_h(x)+n-\min(n,h).
\end{aligned}
\end{equation}
Both $F$ and $Q$ are nonincreasing under $S_h$, and
\begin{equation}\label{p1-eq:orig-1-6}
 |F(x)-F(S_hx)|\le hF_h(x)\le F(x)+F(S_hx).
\end{equation}
Consequently,
\begin{equation}\label{p4-eq:cost-1.4}
 C_h(x)\le n+\frac{F(x)+F(S_hx)}h
          \le n+\frac{2F(x)}h.
\end{equation}
\end{proposition}

\begin{proof}
Each successful insertion shift crosses one larger predecessor in its
chain. Each within-chain inversion is crossed exactly once, giving
$M_h=I_h$. Every key except the first in a nonempty chain contributes
at most one terminating unsuccessful comparison.

Relabel a chain by ordinal positions and the relative ranks of its keys.
Its contribution to $F_h$ is the ordinary footrule of that permutation.
The inequalities $I\le F\le2I$ from~\cite[Theorem~2]{DG77}, summed over
the chains, give the first line of~\eqref{p1-eq:orig-1-1}.

A chain sort can be decomposed into exchanges of inverted ranks $a>b$
at positions $i<j$. Such an exchange does not increase $F$, since
\[
 |a-i|+|b-j|\ge|a-j|+|b-i|,
\]
and decreases $Q$ by $2(j-i)(a-b)$. The triangle and reverse triangle
inequalities, summed over keys, prove~\eqref{p1-eq:orig-1-6}.
The cost bound then follows from $I_h\le F_h$. When $h\ge n$,
all chains have at most one key and the assertions are immediate.
\end{proof}

There is also a budget shared by \emph{all} passes. Realize each successful
shift by exchanging the inserted key $b$ with the larger predecessor $a$
in its chain. At physical positions $i<j$ this removes exactly
$1+2\#\{i<k<j:b<x_k<a\}$ global inversions. Hence, on every input and
every $p$-pass table,
\begin{equation}\label{p4-eq:validation-budget}
 C_w(x)\le I_1(x)+np\le n(n-1)/2+np .
\end{equation}
For any random state $Z$, Cauchy--Schwarz and Jensen give
\begin{equation}\label{p4-eq:cost-1.6}
 F(Z)\le\sqrt{nQ(Z)},\qquad
 \mathbb EF(Z)\le\sqrt{n\mathbb EQ(Z)}.
\end{equation}
In particular, $\mathbb EF(P(\pi))\le n\sqrt{X(P)}$.

\section{The spectral contraction proof}\label{p4-sec:spectrum}
\begin{theorem}[Parameterized spectral estimate]\label{p4-thm:general-spectrum}
Let $c\ge1$ be an integer, let $M,H,R$ be positive real numbers, and let
$g_1>\cdots>g_k\ge1$ be any nonempty word. Suppose the finite nonempty
menu $G$ of positive integers satisfies
\begin{equation}\label{p4-eq:general-menu-hypotheses}
 |G|\ge\frac cM,\qquad
 \max_{h\in G}h\le Hc,\qquad
 g_1\le Rc,\qquad
 \gcd(h,g_1,\ldots,g_k)=1\quad(h\in G).
\end{equation}
For any positive integers $D,m$, set
\begin{equation}\label{p4-eq:general-spectrum-coefficients}
\begin{aligned}
 \alpha&=(2m-1)M\frac{4H}{D}+4(1+D^2)2^{-m},\\
 \beta&=MHRD+(2m-1)M\left(8H^2+\frac{4H}{D}\right)+2H.
\end{aligned}
\end{equation}
Then, for every integer $n\ge1$ and every permutation state $x$ of length $n$,
\begin{equation}\label{p4-eq:spec-5.1}
 \frac1{|G|}\sum_{h\in G}Q(S_hPx)\le\alpha Q(x)+\beta cF(x).
\end{equation}
\end{theorem}

Fix parameters satisfying~\eqref{p4-eq:general-menu-hypotheses} and
put $z=Px$. Only the small-denominator estimate uses the anchor word;
the other estimates concern the entrance state $z$ of the menu pass.
\subsection{Cut statistics and the one-pass identity (S1)}\label{p4-sec:spec-cut}
For each threshold $1\le T\le n$, define
\[
 u_i=\mathbf1_{x_i<T}-\mathbf1_{i<T},\qquad
 s_T=\sum_i|u_i|,\qquad V_T=\sum_i(i-T)u_i.
\]
Extend $u=u_{T,x}$ and all its restrictions by zero to $\mathbb Z$.
The full vector has entries in $\{-1,0,1\}$ and sum zero; negative
entries lie left of $T-\tfrac12$ and positive entries right of it.
Consequently $V_T=\sum_i|i-T+\tfrac12||u_i|\ge0$, and
\begin{equation}\label{p4-eq:spec-1.1}
 \sum_{T=1}^n s_T=F(x),\qquad 2\sum_{T=1}^n V_T=Q(x).
\end{equation}
Indeed, position $i$ contributes to exactly $|i-x_i|$ thresholds.
Writing $d_i=i-x_i$, summing its arithmetic progression gives
$\sum_T(i-T)u_i=d_i(d_i-1)/2$ for either sign of $d_i$;
then use $\sum_i d_i=0$.

\label{p4-sec:spec-monotonicity}
Both $s_T$ and $V_T$ are nonincreasing under a pass. On each $h$-chain
$r$, let $b_r$ count small keys and $a_r$ count positions below $T$.
Sorting minimizes the sum of positions of those $b_r$ keys, hence $V_T$.
After sorting, the cut discrepancy is a segment of length $|b_r-a_r|$;
before sorting its absolute sum is at least
$|\sum_{i\equiv r\pmod h}u_i|=|b_r-a_r|$.
This proves the assertion for $s_T$ as well.

Put $e_r=b_r-a_r$, so $\sum_r e_r=0$. The difference of the actual
and ideal prefix-position sums on chain $r$ is
$r(b_r-a_r)+h[b_r(b_r-1)-a_r(a_r-1)]/2$. Therefore
\begin{equation}\label{p4-eq:spec-1.2}
 2V_T(S_hx)=\sum_{r=0}^{h-1}
 \left[h e_r^2+\{2(r+ha_r-T)-h\}e_r\right].
\end{equation}
Set $e(t)=\exp(-2\pi\mathrm i t)$ and
$\widehat u(\theta)=\sum_i u_i e(i\theta)$.
The residue sums $e_r$ are unchanged by the pass, so
$\widehat u_T(a/h)=\sum_r e_r e(ra/h)$ using the entrance vector.
Finite-grid orthogonality
$\sum_{a=0}^{h-1}e(ka/h)=h\mathbf1_{h\mid k}$ and
$\widehat u_T(0)=0$ give
\begin{equation}\label{p4-eq:spec-1.3}
 h\sum_r e_r^2=\sum_{a=1}^{h-1}|\widehat u_T(a/h)|^2.
\end{equation}

For the linear term define $P_h(z)=v(h-v)$, where
$v=z\bmod h\in\{0,\ldots,h-1\}$. Directly, including $v=h-1$,
\begin{equation}\label{p4-eq:spec-1.4}
 P_h(z)-P_h(z+1)=2(z\bmod h)+1-h.
\end{equation}
Since $T\le n$, the ideal prefix count is
$a_r=-\lfloor(r-T)/h\rfloor$ for every $0\le r<h$, including empty
chains. Hence $r+ha_r-T=(r-T)\bmod h$, and the coefficient of $e_r$ is
\[
 c_r=2(r+ha_r-T)-h=P_h(r-T)-P_h(r-T+1)-1.
\]
Using periodicity and $\sum_i u_i=0$ yields
\[
 \sum_r c_re_r=\sum_i[P_h(i-T)-P_h(i-T+1)]u_i.
\]
For each $i$, the two threshold sums telescope:
\[
\begin{aligned}
 &\sum_{T=1}^n[P_h(i-T)-P_h(i-T+1)]u_{T,x,i}\\
 &\quad=[P_h(i-n)-P_h(i-x_i)]-[P_h(i-n)-P_h(0)]
       =-P_h(i-x_i).
\end{aligned}
\]
Combining~\eqref{p4-eq:spec-1.1}--\eqref{p4-eq:spec-1.3} gives the exact identity
\begin{equation}\tag{S1}\label{p4-eq:S1}
 Q(S_hx)=\sum_{T=1}^n\sum_{a=1}^{h-1}|\widehat u_T(a/h)|^2
         -\sum_iP_h(i-x_i).
\end{equation}
The correction is nonpositive because $P_h\ge0$. This sign is obtained
only after summing all thresholds: the individual linear term
$\sum_r c_re_r$ in~\eqref{p4-eq:spec-1.2} can have either sign.

\subsection{Primitive frequencies at small denominators (S2)}\label{p4-sec:spec-small}
For the menu-pass entrance state $z=Px$ and positive integer cutoff $D$,
we prove
\begin{equation}\tag{S2}\label{p4-eq:S2}
\frac1{|G|}\sum_{h\in G}
\sum_{\substack{0<a<h\\h/\gcd(h,a)\le D}}
|\widehat u_{T,z}(a/h)|^2
\le MHg_1D\,s_T(x).
\end{equation}
For $0<a<h$, the reduced denominator of $a/h$ is
$d=h/\gcd(h,a)\ge2$. For fixed $d$, write $a=(h/d)a'$ with $\gcd(a',d)=1$. Then $a/h=a'/d$, so the Fourier value is unchanged. The left side of~\eqref{p4-eq:S2} is consequently
\begin{equation}\label{p4-eq:spec-denominator-decomposition}
\frac1{|G|}\sum_{2\le d\le D}
\sum_{\substack{h\in G\\d\mid h}}
\sum_{\substack{0<a'<d\\\gcd(a',d)=1}}
|\widehat u_{T,z}(a'/d)|^2.
\end{equation}
Fix $d\mid h$, $2\le d\le D$. The joint gcd condition supplies
an anchor not divisible by $d$. Let $g$ be the last such anchor in execution order.
After the $g$-pass, the small-key indicator on each $g$-chain is a prefix of length $b_r$, while the ideal indicator is a prefix of length $a_r$. Their difference is a segment of one sign of length $\ell_r=|b_r-a_r|$; the lengths sum to $s_T$ at that exit.

For a segment of length $b=\ell_r$, the Fourier contribution is
\[
\pm e(ra'/d)\sum_{j=j_0}^{j_0+b-1}e(jga'/d).
\]
Put $\delta=\gcd(d,g)$ and $q=d/\delta$. Since $d\nmid g$, $q>1$.
For every primitive numerator $a'$, the ratio $e(ga'/d)$ has order $q$,
so every $q$ consecutive terms cancel. Removing complete $q$-blocks
from the same end leaves $b'=b\bmod q$ positions. For each $a'$, the
Fourier sum over these positions equals the sum over the original segment.
Their residues modulo $d$ are distinct because $jg\bmod d$ has period $q$.

Write their residues as $p_1,\ldots,p_{b'}$. Orthogonality on the complete $d$-grid gives
\[
\begin{aligned}
\sum_{a''=0}^{d-1}\left|\sum_{k=1}^{b'}e(p_ka''/d)\right|^2
&=\sum_{j,k}\sum_{a''=0}^{d-1}e((p_j-p_k)a''/d)\\
&=db'.
\end{aligned}
\]
Primitive numerators form a subset of this grid, so the sum of squared single-chain contributions over $0<a'<d$ with $\gcd(a',d)=1$ is at most $db'\le db$.

At the exit of the $g$-pass, the Fourier value is a sum of at most $g$ chain contributions, since the number of nonempty chains is $\min(g,n)\le g$. By Cauchy--Schwarz,
\[
\left|\sum_r\mathrm{contribution}_r\right|^2
\le g\sum_r|\mathrm{contribution}_r|^2.
\]
Write $\ell'_r=\ell_r\bmod q$. Summing over primitive numerators and using the preceding bound gives
\[
\begin{aligned}
\sum_{\substack{0<a'<d\\\gcd(a',d)=1}}
|\widehat u_{T,\,g\text{-exit}}(a'/d)|^2
&\le gd\sum_r \ell'_r\\
&\le gd\sum_r \ell_r
=gd\,s_T(g\text{-exit}).
\end{aligned}
\]
Monotonicity and $g\le g_1$ therefore imply
\begin{equation}\label{p4-eq:spec-2.6}
\sum_{\substack{0<a'<d\\\gcd(a',d)=1}}
|\widehat u_{T,\,g\text{-exit}}(a'/d)|^2
\le g_1d\,s_T(x).
\end{equation}

Every later anchor is divisible by $d$ and permutes keys within residue
classes modulo $d$. Thus the small-key counts in these classes, and
hence every Fourier value at $a'/d$, agree at the $g$-exit and at $z$.
Equation~\eqref{p4-eq:spec-2.6} applies at the menu entrance.
Finally, all menu gaps lie in $[1,Hc]$, which contains at most $\lfloor Hc/d\rfloor$ multiples of $d$. Thus
\begin{equation}\label{p4-eq:spec-2.7}
\#\{h\in G:d\mid h\}\le\frac{Hc}{d}.
\end{equation}
Using~\eqref{p4-eq:spec-2.6} and~\eqref{p4-eq:spec-2.7} in~\eqref{p4-eq:spec-denominator-decomposition}, we obtain
\[
\begin{aligned}
\text{left side of \eqref{p4-eq:S2}}
&\le\frac1{|G|}\sum_{2\le d\le D}\frac{Hc}{d}\,g_1d\,s_T(x)\\
&\le\frac{Hcg_1D}{|G|}\,s_T(x)
\le MHg_1D\,s_T(x),
\end{aligned}
\]
which proves~\eqref{p4-eq:S2}.

\subsection{The large sieve for short supports (S3)}\label{p4-sec:spec-large}
Suppose $v$ is supported in an interval of $L$ consecutive positions, and let
\[
E_h^>(v)=\sum_{\substack{0<a<h\\h/\gcd(h,a)>D}}
|\widehat v(a/h)|^2.
\]
We prove
\begin{equation}\tag{S3}\label{p4-eq:S3}
\frac1{|G|}\sum_{h\in G}E_h^>(v)
\le M\left(8H^2c+\frac{2HL}{D}\right)\sum_i|v_i|^2.
\end{equation}
Put $B=Hc$. As in~\eqref{p4-eq:spec-denominator-decomposition}, group the frequencies by their reduced fractions $a'/d$, now with $d>D$ and $d\mid h\le B$. A fixed denominator appears in at most
\[
\#\{h\in G:d\mid h\}\le\left\lfloor\frac Bd\right\rfloor\le\frac Bd
\]
candidate grids. For dyadic bands $q\le d<2q$, where $q=2^jD$ and $j\ge0$, each reduced fraction has multiplicity at most $B/q$. Within a fixed $h$ it corresponds to the unique numerator $a=(h/d)a'$. If $D>B$, no frequencies occur and~\eqref{p4-eq:S3} is immediate.

Distinct reduced fractions of denominators below $2q$ are separated
on the circle by at least $(2q)^{-2}$: both their difference in modulus
and its complement are positive integer multiples of $1/(dd')$.
\label{p4-sec:spec-sampling}\label{p4-lem:large-sieve}\label{p4-lem:sampling}
Apply Montgomery and Vaughan's large sieve~\cite[Theorem~1]{MV73}
to the $L$ consecutive integer positions supporting $v$ and the distinct
fractions in this
band, with $\delta=(2q)^{-2}$. Their circular separation gives
\begin{equation}\label{p4-eq:spec-3.2}
 \sum_{\text{distinct fractions in the band}}|\widehat v|^2
 \le(4q^2+L)\sum_i|v_i|^2.
\end{equation}

Accounting for multiplicity, one band's contribution to $\sum_{h\in G}E_h^>(v)$ is at most
\[
\frac Bq(4q^2+L)\sum_i|v_i|^2.
\]
For $q=2^jD\le B$,
\[
\sum_{\text{bands}}\frac Bq(4q^2+L)
=4B\sum_{q\le B}q+LB\sum_{q\le B}\frac1q.
\]
The first geometric sum is less than $2B$, and the second is at most
$D^{-1}\sum_{j\ge0}2^{-j}=2/D$. Consequently
\[
\begin{aligned}
\sum_{h\in G}E_h^>(v)
&\le\left(8B^2+\frac{2LB}{D}\right)\sum_i|v_i|^2\\
&=c\left(8H^2c+\frac{2HL}{D}\right)\sum_i|v_i|^2.
\end{aligned}
\]
Dividing by $|G|$ and using $|G|\ge c/M$ proves~\eqref{p4-eq:S3}.

\subsection{Spatial localization and distant cross terms (S4)}\label{p4-sec:spec-rings}
The bound~\eqref{p4-eq:S3} depends on support length. We decompose $u_{T,z}$ into rings according to distance from the cut, then control their weighted lengths by $s_T$ and $V_T$.

Abbreviate $u=u_{T,z}$, $s=s_T(z)$, and $V=V_T(z)$. Let $R_k=2^kc$. Assign position $i$ to the first $k\ge0$ satisfying
\[
\left\lfloor\left|i-T+\tfrac12\right|\right\rfloor<R_k.
\]
Let $u_k$ be the restriction of $u$ to ring $k$, and put $s_k=\sum_i|(u_k)_i|$.

For the integer $d=i-T$,
\[
\left\lfloor|d+\tfrac12|\right\rfloor
=\begin{cases}d,&d\ge0,\\-d-1,&d<0,\end{cases}
\qquad
\left\lfloor|d+\tfrac12|\right\rfloor=|d+\tfrac12|-\tfrac12.
\]
It follows that
\[
\sum_i\left\lfloor\left|i-T+\tfrac12\right|\right\rfloor|u_i|
=V-\frac s2\le V.
\]
Ring $k$ is contained in $[T-R_k,T+R_k-1]$, an interval of $2R_k$ positions. For $k\ge1$, it may have two components on opposite sides of the cut, but~\eqref{p4-eq:S3} applies with $L=2R_k$.

On ring $k\ge1$, the floored distance is at least $R_{k-1}=R_k/2$, and thus $2R_k$ is at most four times that distance. Ring $0$ is handled directly by $2R_0=2c$. Hence
\begin{equation}\label{p4-eq:spec-4.1}
\begin{aligned}
\sum_k2R_ks_k
&\le2cs_0+4\sum_{k\ge1}\sum_{i\text{ in ring }k}
\left\lfloor\left|i-T+\tfrac12\right|\right\rfloor|u_i|\\
&\le2cs+4\left(V-\frac s2\right)
\le2cs+4V.
\end{aligned}
\end{equation}

Fix a positive integer $m$. Since $u=\sum_ku_k$, at every frequency
\[
|\widehat u|^2=\sum_k|\widehat u_k|^2
+2\sum_{j<k}\operatorname{Re}(\overline{\widehat u_j}\widehat u_k).
\]
For $0<k-j<m$, the two nearby rings satisfy
$2|\widehat u_j||\widehat u_k|\le|\widehat u_j|^2+|\widehat u_k|^2$.
This holds pointwise in frequency, hence also after summing over the large-denominator frequencies. Each square term is charged once for its diagonal occurrence and once for each nearby ring, at most $2m-1$ times in total. Therefore the diagonal and nearby-ring contribution is at most
$(2m-1)\sum_kE_h^>(u_k)$.

Apply~\eqref{p4-eq:S3} separately to each ring. Here $L=2R_k$ and
$\sum_i|(u_k)_i|^2=s_k$, because the nonzero entries have modulus $1$. Averaging over $h$ and using~\eqref{p4-eq:spec-4.1},
\[
\begin{aligned}
\frac1{|G|}\sum_h\sum_kE_h^>(u_k)
&\le M\left(8H^2cs+\frac{2H}{D}\sum_k2R_ks_k\right)\\
&\le M\left(8H^2cs+\frac{2H}{D}(2cs+4V)\right).
\end{aligned}
\]
Multiply this bound by $2m-1$.

The following estimate retains the correlations between positions in the
same residue class, including those in disjoint physical supports.
\begin{lemma}[Finite-grid correlation]\label{p4-lem:grid-correlation}
Let $h,D,\ell$ be positive integers, and let $v,w$ be finitely supported
complex sequences on $\mathbb Z$. Suppose that $|w_j|\le1$ and that
$w$ is supported in an interval of $\ell$ consecutive integers. For any
$\mathcal R\subseteq\{0,\ldots,h-1\}$ with $|\mathcal R|\le D^2$,
\[
 \left|\sum_{\substack{0\le a<h\\a\notin\mathcal R}}
 \overline{\widehat v(a/h)}\widehat w(a/h)\right|
 \le [h+(1+D^2)\ell]\sum_i|v_i|.
\]
\end{lemma}
\begin{proof}
Finite-grid orthogonality gives
\begin{equation}\label{p4-eq:spec-4.2}
 \sum_{a=0}^{h-1}\overline{\widehat v(a/h)}\widehat w(a/h)
 =h\sum_{i\equiv j\pmod h}\overline{v_i}w_j.
\end{equation}
For each $i$, the supporting interval of $w$ contains at most
$\ell/h+1$ positions congruent to $i$ modulo $h$. Thus the full-grid
sum has modulus at most $(h+\ell)\sum_i|v_i|$. Each removed term has
modulus at most
\[
 |\widehat v(a/h)||\widehat w(a/h)|
 \le\ell\sum_i|v_i|.
\]
Subtracting at most $D^2$ such terms proves the bound.
\end{proof}

For each $k\ge m$, combine the inner rings into
\[
 w_k=\sum_{j\le k-m}u_j.
\]
Their physical supports are disjoint, so every coefficient of $w_k$
has modulus at most $1$. Its support lies in an interval of
$\ell=2R_{k-m}$ positions. Every distant pair $(j,k)$ with $k-j\ge m$
is included exactly once.

Remove from the full $h$-grid the numerators with reduced denominator
at most $D$, including $a=0$, whose denominator is $1$. Their number is
\[
 |\mathcal R|
 =\sum_{\substack{d\mid h\\d\le D}}\varphi(d)
 \le\sum_{d=1}^D d=\frac{D(D+1)}2\le D^2.
\]
Applying Lemma~\ref{p4-lem:grid-correlation} with $v=u_k$ and $w=w_k$,
and accounting for both conjugate cross terms, bounds the distant-ring
contribution for this $k$ by
\[
 2[h+(1+D^2)\ell]s_k.
\]

Since $h\le Hc$, the terms $2hs_k$ contribute at most $2Hcs$ after averaging over $h$ and summing over $k$. For the remaining terms, use
\[
\ell=2R_{k-m}=4\cdot2^{-m}\,2^{k-1}c
\le4\cdot2^{-m}
\left\lfloor\left|i-T+\tfrac12\right|\right\rfloor
\]
at every position in ring $k$. Thus
\[
\begin{aligned}
\sum_{k\ge m}2(1+D^2)\ell s_k
&\le8(1+D^2)2^{-m}
\sum_i\left\lfloor\left|i-T+\tfrac12\right|\right\rfloor|u_i|\\
&\le8(1+D^2)2^{-m}V.
\end{aligned}
\]
Combining the diagonal, nearby, and distant contributions proves
\begin{equation}\tag{S4}\label{p4-eq:S4}
\begin{aligned}
\frac1{|G|}\sum_{h\in G}E_h^>(u_{T,z})
\le{}&(2m-1)M
\left(8H^2cs+\frac{2H}{D}(2cs+4V)\right)\\
&+2Hcs+8(1+D^2)2^{-m}V.
\end{aligned}
\end{equation}
These three classes partition all terms in the expansion.

The term $2Hcs$ is retained because~\eqref{p4-eq:spec-4.2} pairs
congruent positions, even in disjoint supports. Neither a ring nor
$w_k$ is assumed to have sum zero; the zero frequency was included
among the removed terms.

\subsection{Conclusion and calibration}\label{p4-sec:spec-calibration}
\begin{proof}[Proof of Theorem~\ref{p4-thm:general-spectrum}]
Apply~\eqref{p4-eq:S1} to $z=Px$, discard its nonpositive
periodic correction, and split the Fourier energy at reduced denominator
$D$. Summing~\eqref{p4-eq:S2} and~\eqref{p4-eq:S4} over thresholds, using
\eqref{p4-eq:spec-1.1}, gives
\[
\begin{aligned}
 \frac1{|G|}\sum_{h\in G}Q(S_hz)
 \le{}&MHg_1D\,F(x)\\
 &+\left[(2m-1)M\left(8H^2+\frac{4H}{D}\right)+2H\right]cF(z)\\
 &+\left[(2m-1)M\frac{4H}{D}+4(1+D^2)2^{-m}\right]Q(z).
\end{aligned}
\]
The coefficient of $Q(z)$ uses $\sum_TV_T(z)=Q(z)/2$. All coefficients
are nonnegative. Monotonicity gives $F(z)\le F(x)$ and $Q(z)\le Q(x)$;
then $g_1\le Rc$ yields the stated $\alpha$ and $\beta$.
\end{proof}

\begin{proof}[Proof of Theorem~\ref{p4-thm:menu-family}]
In Theorem~\ref{p4-thm:general-spectrum}, take $D=2^t$ and $m=3t+3$.
Then
\[
 \alpha=\frac{4MH(6t+5)}{2^t}
       +\frac12(2^{-t}+2^{-3t})\longrightarrow0.
\]
Choose an integer $t\ge0$ with $\alpha\le\varepsilon$ and put $B=\beta$.
\end{proof}

\section{Which gap restrictions preserve optimal sorting?}\label{sec:catalogue-proof}

\paragraph{A block inside any primitive periodic tail.}
Fix $R\ne\varnothing$ with $d=1$. Choose a multiple $c_0$ of $q$
above the exceptional gaps, with $c_0\ge2q$, and set $c_j=8^jc_0$.
Choose any $a_0\in R$. At center $c=c_j$ the block consists of
\[
 \{3c+a:a\in R\}\cup\{3c+a_0+q\}\quad\text{in decreasing order},
 \qquad
 G_c=\{c\le h<2c:h\bmod q\in R\}.
\]
Every anchor lies in $[3c,4c)$ and every gap belongs to $\mathcal A$.
A common divisor of the anchors divides the difference $q$, hence
divides each $a\in R$ because $q\mid c$. Conversely $d$ divides them
all. The menu contains exactly $(c/q)|R|$ gaps by complete periods.
A block at $c/8$ starts below $c/2$, so all concatenations decrease
strictly. Use every center satisfying $4c<n$, largest first. For the
largest used center $c_J$ we have $n\le32c_J$; if none is used,
$n\le4c_0$. An implementation can sample a menu gap by choosing a
period and an allowed residue independently and uniformly.
The \proofsource{certificates/periodic-catalogues/periodic_catalogues.py}{reference sampler}
also computes the stopping thresholds below.

\begin{proof}[Proof of Theorem~\ref{thm:resolution}]
Apply Theorem~\ref{p4-thm:menu-family} with density parameter
$q/|R|$, size parameters $2,4$, and $\alpha=1/128$. Denote its
constant by $\beta$. For a random entrance state $Z$, put
$X=\mathbb E Q(Z)/n$. Choose the menu gap independently and uniformly.
By conditioning on $Z$ and using $\mathbb EF(Z)\le n\sqrt X$,
\[
 X_{\mathrm{out}}\le\alpha X+\beta c\sqrt X.
\]
Alternatively, for any prescribed entrance law, a gap minimizing
$\mathbb E Q(S_hPZ)$ over $G_c$ satisfies the same bound. Use this choice
recursively to obtain one fixed table for the specified input law.
In the random case sample the entire table before reading the input.

Choose $K\ge\max(4,16\beta)$. The initial bound $X\le n^2$ gives
$X\le(8Kc_J)^2$. At center $c$, an entrance bound $X\le(8Kc)^2$
implies $X_{\mathrm{out}}\le (64\alpha+8\beta/K)K^2c^2\le K^2c^2$.
This is the next entrance budget. All gaps in the block are at least $c$.
Since $F$ never increases and $C_h\le n+2F/h$
(Proposition~\ref{p1-prop:cost}), each pass costs at most $(1+16K)n$
in mean. Each block has $|R|+2$ passes.

For requested error $s$, stop after the first block with $Kc\le s$.
If none exists, append gap $1$ and sort exactly. Each preceding center
exceeds $s/K$; since the centers are geometric and $c_J<n/4$, their
number is $O_{\mathcal A}(1+\log(n/s))$. The chosen block gives
$\mathbb EQ\le ns^2$. If needed, the final pass costs at most
$n+\mathbb EF\le(1+Kc_0)n$; when there are no blocks, $n\le4c_0$
bounds its cost by $O_{\mathcal A}(n)$. Thus one schedule provides
all the stated prefix expectations.
\end{proof}

\paragraph{The cost of a fixed suffix.}
Assume $d>1$. Take any decreasing subsequence of the permitted
nonmultiples of $d$ and append $1$, writing $h_1>\cdots>h_t=1$.
The empty choice gives the suffix $(1)$. Set $D_0=d$ and
$D_j=\gcd(D_{j-1},h_j)$. We can choose a legal prefix for this suffix
so that the complete table has mean comparison count
\begin{equation}\label{eq:divisor-suffix}
 \frac{\sqrt\pi}{8} n^{3/2}\sum_{j=1}^t
     \frac{D_{j-1}-D_j}{h_j\sqrt{D_{j-1}}}
     +O_{\mathcal A}(n\log n).
\end{equation}
The expectation is over a uniform permutation. Minimizing the displayed
coefficient over suffixes gives an upper bound for $\limsup m_n(\mathcal A)/n^{3/2}$.

To construct the prefix, divide the tail period and residues by $d$.
On these primitive quotient classes use the blocks above with one common
draw, omitting the final insertion. Choose the fixed smallest center
$c_0$ large enough that every lifted gap exceeds all exceptions and the
cutoff. Use quotient size $N=\lceil n/d\rceil$ and lift $g$ to $dg<n$.
Pad any class of size $N-1$ by a final largest key, which stays in place.
The block budgets give expected prefix cost $O_{\mathcal A}(n\log n)$
on each fixed input. Averaging over a uniform permutation gives a fixed
prefix with the same mean bound.
For all sufficiently large $n$ the last block includes a fixed set of
anchors of gcd $d$.

Write $I=I_1$. The classical two-pass mean is
\begin{equation}\label{eq:classical-class-cost}
 \mathbb E I(S_D\pi)=c_D n^{3/2}+O_D(n),\qquad
 c_D=\frac{\sqrt\pi(D-1)}{8\sqrt D}.
\end{equation}
Take $(c,h,g)=(1,D,1)$ in Janson and Knuth's second-pass
formula~\cite[Theorem~2, (9.2)]{JK97}. For $D=1$ the count is zero.

\begin{lemma}[Residue-class inversion transfer]\label{lem:residue-transfer}
Let $z$ be a permutation of length $n$, let $D,h\ge1$ be integers, and
put $y=S_Dz$, $e=\gcd(D,h)$ and $b=h/e$. Suppose each key in $z$ is
within $L$ local slots of its position in $y$ on its $D$-chain, for
an integer $L\ge0$. Then
\[
 \left|I_h(z)-\frac{1}{b}I_e(y)\right|
 \le \frac{nD}{h}\,(2L+b-1).
\]
\end{lemma}
\begin{proof}
Fix a key $v$ at positions $i$ in $z$ and $i'$ in $y$.
They differ by at most $DL$ and are congruent modulo $D$.
Consider a $D$-chain $r\equiv i\bmod e$ of length $N$.
In $y$ the keys below $v$ occupy the first $k$ slots. In $z$ the slots
occupied by these keys include the first $\max(0,k-L)$ and lie within
the first $\min(N,k+L)$. Let $\ell$ count the slots in the first $k$
whose physical position is after $i'$. Cutting each bounding prefix
after $i$ gives two intervals whose lengths differ from $\ell$ by at
most $2L$. The cut and the other endpoint each move by at most $L$ slots. This also covers empty intervals and short chains.

The slots in chain $r$ congruent to $i$ modulo $h$ form one residue
class modulo $b$ in local coordinates, since $\gcd(D/e,b)=1$.
An interval of $m$ slots therefore contains $m/b$ such slots with
absolute error at most $(b-1)/b$. The number of $h$-chain inversions
from $v$ into $r$ lies between the counts for the two bounding
intervals, within $(2L+b-1)/b$ of $\ell/b$. Summing over $n$ pivot
keys and the $D/e$ compatible residues proves the claim.
\end{proof}

Before a suffix gap $h$, all preceding gaps preserve each original
$D$-class, so $S_Dz=S_D\pi$. Subsequent sorts preserve every completed
gap order. The fixed anchors and the completed suffix gaps have gcd
$D$ and generate all sufficiently large multiples of $D$ as sorted
distances~\cite[pp.~211--213, Lemmas 1--2]{IS85}. Thus every inversion
within a $D$-chain spans at most $L=O_{\mathcal A}(1)$ local slots.
A key's signed local rank error is the difference between its numbers
of smaller successors and larger predecessors, each at most $L$.
Lemma~\ref{lem:residue-transfer} now gives
$I_h(z)=(e/h)I_e(S_D\pi)+O_{\mathcal A}(n)$, uniformly in the input
and the prefix draw.
Within each original $e$-class the relative ranks are uniform, and $S_D$
sorts with quotient gap $D/e$. Apply \eqref{eq:classical-class-cost} at
the class sizes $\lfloor n/e\rfloor,\lceil n/e\rceil$. The mean for this
pass is $\sqrt\pi(D-e)n^{3/2}/(8h\sqrt D)+O_{\mathcal A}(n)$, including
at most $n$ stopping comparisons. Summing proves \eqref{eq:divisor-suffix}
for the chosen prefix, and also in mean over the random prefix and an
independent uniform input.
Processing the exceptions in descending order, a dynamic program at
each divisor retains the cheaper of skipping the gap and paying for the
transition $D\mapsto\gcd(D,h)$. The compulsory last gap is $1$.

\begin{proof}[Proof of Theorem~\ref{thm:catalogue}]
For $d=1$, Theorem~\ref{thm:resolution} gives a complete legal table
for the uniform input law. Binary comparison trees give the matching
lower bound $\log_2(n!)$ (Appendix~\ref{p4-sec:entropy}).

For $d>1$, let $H$ be the largest permitted nonmultiple of $d$, including
$1$. Before the first gap at most $H$, keys remain in their original
$d$-classes. Sorting them within these classes can only decrease global
inversions, so the entrance state has at least $I(S_d\pi)$.
Each subsequent shift removes at most $2H-1$ inversions
(Section~\ref{p4-sec:cost}). Thus \eqref{eq:classical-class-cost} gives
the required lower order, and when $H=1$ it gives the exact leading
coefficient attained by \eqref{eq:divisor-suffix} with suffix $(1)$.

For $d=2$, the largest odd gap is $h=H$. In the same entrance state
$z$, sorting the parity classes can only reduce $F$, so $F(z)\ge
F(S_2\pi)$. The two increasing parity chains rule out a decreasing
triple. The footrule equality characterization gives $F(S_2\pi)=2I(S_2\pi)$
\cite[Remarks 3--4]{DG77}\cite[Theorems~1.1 and 4.1]{PT15}.
Each suffix shift reduces $F$ by at most $2h$. The suffix therefore
costs at least $I(S_2\pi)/h$ on every input. Equation~\eqref{eq:divisor-suffix}
attains this coefficient by taking $h$ followed, if $h>1$, by $1$.
A table omitting $h>1$ has a strictly smaller largest odd gap, so its
lower coefficient is strictly greater. There are only finitely many
choices, proving the eventual necessity of $h$.

For a finite catalogue the first gap $g\le B$ costs
$n^2/(4g)+O_B(n)$ in uniform mean, by summing the mean inversions of
its chains~\cite[Theorem~2, (9.1)]{JK97}. For $n>B>1$ the table $(B,1)$
pays this first cost and has $O_B(n^{3/2})$ inversions left by
\eqref{eq:classical-class-cost}. For $B=1$ insertion alone suffices.
Any smaller first gap has a strictly higher quadratic coefficient,
which proves the final assertion.
\end{proof}

\begin{corollary}[Nested divisor exceptions]\label{cor:nested-exceptions}
Let the permitted nonmultiples of $d>1$ be exactly
$b_1>\cdots>b_k>1$, where $b_0=d$ and $b_j\mid b_{j-1}$ for
$1\le j\le k$, with $b_1<d$ when $k>0$. Set $b_{k+1}=1$.
Then \eqref{eq:divisor-suffix} with suffix $(b_1,\ldots,b_k,1)$ is
the expansion of $m_n(\mathcal A)$ itself. For all sufficiently large
$n$, every exact minimizer uses every $b_j$.
\end{corollary}

\begin{proof}
Suppose $e>1$ divides every nonfinal gap. Write $n_r$ for the sizes
of the $e$ residue classes and $\mathcal A_e=\{g/e:g\in\mathcal A,\ g>e\}$.
Immediately before the physical gap $1$, each successful exchange
in a reference $e$-sort removes at least one global inversion. The
within-class memberships are still the original ones, hence
$I(z)\ge I(S_e\pi)+I_e(z)$. All prefinal comparisons split exactly
over the classes. In each class discard oversized quotient gaps
(they have no comparisons), and append gap $1$ if needed. Completing
the quotient tables adds at most $I_e(z)+n$ comparisons in total.
Each class has uniform relative ranks, so for $n\ge2e$
\begin{equation}\label{eq:quotient-lower}
 m_n(\mathcal A)\ \ge\ \mathbb E I(S_e\pi)
                +\sum_{r=0}^{e-1}m_{n_r}(\mathcal A_e)-n .
\end{equation}
Use $e=b_k$ and induct on $k$, starting with the pure-multiple case
of Theorem~\ref{thm:catalogue}. The lower coefficient is $c_e$ plus
the quotient coefficient divided by $\sqrt e$, exactly the sum in
\eqref{eq:divisor-suffix} for the full suffix. Its upper bound is
already attained. Applying the same result to any subchain shows that
deleting an intermediate $b$ between $D>b>t$ increases the coefficient
by $\sqrt\pi(b-t)(\sqrt D-\sqrt b)/(8tb)>0$. The finitely many proper
subchains are therefore excluded for all sufficiently large $n$.
\end{proof}

The quotient bound also applies when the exceptions do not divide $d$.
If $d=2e$, $e>1$ divides every nonfinal gap, and at least one is a
nonmultiple of $d$, let $h$ be the largest such gap.
The parity result for $\mathcal A_e$ in \eqref{eq:quotient-lower} gives
the coefficient $c_e+\sqrt\pi(d-e)/(8h\sqrt d)$, attained by
\eqref{eq:divisor-suffix} with suffix $(h,1)$.

\section{Further questions}\label{sec:discussion}

For arbitrary finite exceptions at $d\ge3$, does minimizing the coefficient
in \eqref{eq:divisor-suffix} give the optimum over \emph{all} tables?
A converse must also cover prefixes that leave substantial disorder within
the residue classes. For primitive catalogues, can one select a short
deterministic table of optimal uniform-mean order in polynomial time?
Can truncations of one infinite sequence attain this order?

\section{Scope of the Lean proofs}\label{p4-sec:formalization}

The formal model executes chain insertion on slot arrays and counts key
comparisons. Relabeling distinct keys by rank preserves the comparison
trace. The module links below point to revision \texttt{7d131c7}
of the proof repository~\cite{P04Lean}.

\begin{center}\small
\begin{tabularx}{.98\linewidth}{@{}>{\raggedright\arraybackslash}p{.25\linewidth}X@{}}\toprule
Result & Machine-checked scope\\\midrule
Periodic catalogues &
\proofsource{Shellsort/PeriodicMenus.lean}{\path{PeriodicMenus.lean}} proves the
anchor gcd, exact menu size on complete periods, and the obstruction for
every triple of permitted nonfinal gaps in the mod-$210$ example.\\
Scale budgets &
\proofsource{Shellsort/CatalogueSchedules.lean}{\path{CatalogueSchedules.lean}}
propagates arbitrary finite paths from local contraction and charging
hypotheses, including the total charge. It also checks an eightfold
schedule with even anchors $4c+2,4c$ and gap $1$ at the end.\\
Finite exceptions &
\proofsource{Shellsort/ExceptionalGapLower.lean}{\path{ExceptionalGapLower.lean}}
gives a lower bound of $n\sqrt{nd}/(2048H)$ on both the mean shift count
and the mean comparison count if $2\le d\le n$, $H\ge1$, and every gap
above $H$ is a multiple of $d$. It verifies the parity
identity and suffix charge. The \proofsource{Shellsort/ResidueQuotientLower.lean}{quotient
lemma} proves $I(S_ez)+I_e(z)\le I(z)$ on every input.\\
Uniform-input optimum &
\texttt{exists\_optimal\_executed\_family} proves for all $n\ge2$ that
$\log_2(n!)\le m_n\le(1+2^{165})n\log_2n$. A separate witness takes at
most $\lfloor\log_2n\rfloor$ passes.\\
Consecutive triples &
Menu density, legality, pass count, sorting, and the cost charge
\eqref{p4-eq:scale-block-endpoints} hold for the executed blocks.
At seed centers $c\le49\,932$ the pointwise estimate
$\mathbb E_hQ(B_{j,h}x)\le2^{24}cF(x)$ holds for every input $x$ of every length $n$.\\
Weighted and random gaps &
\proofsource{Shellsort/WeightedMenu.lean}{\path{WeightedMenu.lean}} gives
bounded-atom transfer and the executed finite-center bound.
\texttt{random\_block\_propagate} assumes the pointwise estimate.
From an expectation bound over random tables for each fixed input,
\texttt{exists\_short\_table} selects a fixed table for a specified input law.\\\bottomrule
\end{tabularx}
\end{center}
Section~\ref{p4-sec:spectrum} gives the all-scale spectral proof for
arbitrary anchor words. The residue-class transfer (Lemma~\ref{lem:residue-transfer}),
the classification, its leading coefficients, and the accuracy guarantees
in Section~\ref{sec:catalogue-proof} have analytical proofs.
Appendices~\ref{p4-sec:menus}--\ref{p4-sec:distributional-extension}
give the sharper unrestricted coefficient, fixed-input bounds, and
high-probability selection. The supplement lists the theorem roots
and gives instructions for independent kernel replay at the cited revision.

\section*{Use of AI tools}

The author initiated the threshold approach for three passes. OpenAI's
ChatGPT and Codex contributed to the arbitrary-table extension, the
proofs of spectral contraction and multiscale assembly, and the
classification and approximation results for periodic catalogues.
They also helped write verification code, check arithmetic, search the
literature, translate, and edit the manuscript. The author is responsible
for the mathematics, citations, and final text.

\bibliographystyle{plain}
\bibliography{references}

@article{IS85,
 author={Incerpi, Janet and Sedgewick, Robert},
 title={Improved Upper Bounds on {Shellsort}},
 journal={Journal of Computer and System Sciences}, volume={31},
 number={2}, pages={210--224}, year={1985},
 note={\href{https://sedgewick.io/wp-content/themes/sedgewick/papers/1985Improved.pdf}{Author copy}}
}

@article{PT15,
 author={Petersen, T. Kyle and Tenner, Bridget Eileen},
 title={The Depth of a Permutation}, journal={Journal of Combinatorics},
 volume={6}, number={1--2}, pages={145--178}, year={2015},
 note={\href{https://arxiv.org/abs/1202.4765}{arXiv:1202.4765}}
}

@article{GSS09,
 author={Giesen, Joachim and Schuberth, Eva and Stojakovi{\'c}, Milo{\v s}},
 title={Approximate Sorting}, journal={Fundamenta Informaticae},
 volume={90}, number={1--2}, pages={67--72}, year={2009},
 note={\href{https://doi.org/10.3233/FI-2009-0005}{doi:10.3233/FI-2009-0005}}
}

@article{Shannon48,
 author={Shannon, Claude E.}, title={A Mathematical Theory of Communication},
 journal={Bell System Technical Journal}, volume={27}, year={1948},
 pages={379--423, 623--656},
 note={\href{https://doi.org/10.1002/j.1538-7305.1948.tb01338.x}{Part I}}
}

@article{DG77,
  author = {Diaconis, Persi and Graham, Ronald L.},
  title = {Spearman's Footrule as a Measure of Disarray},
  journal = {Journal of the Royal Statistical Society, Series B (Methodological)},
  volume = {39},
  number = {2},
  pages = {262--268},
  year = {1977},
  note = {\href{https://doi.org/10.1111/j.2517-6161.1977.tb01624.x}{doi:10.1111/j.2517-6161.1977.tb01624.x}}
}

@misc{P04Lean,
  author = {Yu, Miaozhen},
  title = {Optimal mean comparisons in ordinary {Shellsort}: {Lean} development},
  year = {2026},
  howpublished = {Project S, P04. \href{https://github.com/EternalYMZ/Optimal-mean-comparisons-in-Shellsort/tree/7d131c7d3f1f51ff13045df423591004fc5737e7}{Source and certificates at revision \texttt{7d131c7}}, Lean 4.36.0}
}

@article{Goodrich2011,
  author = {Goodrich, Michael T.},
  title = {Randomized {Shellsort}: A Simple Data-Oblivious Sorting Algorithm},
  journal = {Journal of the ACM},
  volume = {58},
  number = {6},
  pages = {27:1--27:26},
  year = {2011},
  note = {\href{https://doi.org/10.1145/2049697.2049701}{doi:10.1145/2049697.2049701}}
}

@misc{DuWan26,
  author = {Du, Cheng and Wan, Zongqi},
  title = {{Shellsort} with {$O(n\log n)$} Average-Case Complexity},
  year = {2026},
  howpublished = {\href{https://arxiv.org/abs/2611.27671v1}{arXiv:2611.27671v1}}
}

@article{Hu25,
  author = {Hu, Shengrong},
  title = {{Shell} Sort with Expected Complexity of {$O(n\log_2 n)$}},
  journal = {Theoretical Computer Science},
  volume = {1034},
  pages = {115122},
  year = {2025},
  note = {\href{https://doi.org/10.1016/j.tcs.2025.115122}{doi:10.1016/j.tcs.2025.115122}}
}

@article{JK97,
  author = {Janson, Svante and Knuth, Donald E.},
  title = {{Shellsort} with Three Increments},
  journal = {Random Structures \& Algorithms},
  volume = {10},
  number = {1--2},
  pages = {125--142},
  year = {1997},
  note = {\href{https://arxiv.org/abs/cs/9608105}{arXiv:cs/9608105}}
}

@article{JLV00,
  author = {Jiang, Tao and Li, Ming and Vit{\'a}nyi, Paul M. B.},
  title = {A Lower Bound on the Average-Case Complexity of {Shellsort}},
  journal = {Journal of the ACM},
  volume = {47},
  number = {5},
  pages = {905--911},
  year = {2000},
  note = {\href{https://doi.org/10.1145/355483.355488}{doi:10.1145/355483.355488}}
}

@article{MV73,
  author = {Montgomery, Hugh L. and Vaughan, Robert C.},
  title = {The Large Sieve},
  journal = {Mathematika},
  volume = {20},
  number = {2},
  pages = {119--134},
  year = {1973},
  note = {\href{https://doi.org/10.1112/S0025579300004708}{doi:10.1112/S0025579300004708}}
}

@misc{Sedgewick,
  author = {Sedgewick, Robert},
  title = {Research: {Shellsort}},
  howpublished = {\url{https://sedgewick.io/research/}},
  note = {Accessed November 24, 2026}
}

@article{V18,
  author = {Vit{\'a}nyi, Paul M. B.},
  title = {On the Average-Case Complexity of {Shellsort}},
  journal = {Random Structures \& Algorithms},
  volume = {52},
  number = {2},
  pages = {354--363},
  year = {2018},
  note = {\href{https://arxiv.org/abs/1501.06461}{arXiv:1501.06461}}
}

@article{Yao80,
  author = {Yao, Andrew Chi-Chih},
  title = {An Analysis of {$(h,k,1)$-Shellsort}},
  journal = {Journal of Algorithms},
  volume = {1},
  number = {1},
  pages = {14--50},
  year = {1980},
  note = {\href{https://doi.org/10.1016/0196-6774(80)90003-6}{doi:10.1016/0196-6774(80)90003-6}}
}

@article{PS,
  author = {Plaxton, C. Greg and Suel, Torsten},
  title = {Lower Bounds for {Shellsort}},
  journal = {Journal of Algorithms}, volume = {23}, pages = {221--240}, year = {1997},
  note = {\url{https://research.engineering.nyu.edu/~suel/papers/shell2.pdf}}
}

@misc{Zang26,
  author = {Zang, Zhenghan},
  title = {Improved Lower Bounds of the Time Complexity of {Shellsort}},
  year = {2026}, note = {\href{https://arxiv.org/abs/2607.08997v3}{arXiv:2607.08997v3}}
}

@misc{ZhaoNi26,
  author = {Zhao, Ziqi and Ni, Qingjian},
  title = {When More Generators Hurt: {Shellsort} on Full Product Grids},
  year = {2026}, note = {\href{https://arxiv.org/abs/2608.10696v2}{arXiv:2608.10696v2}}
}
\appendix
\section{Gap menus and averaging}\label{p4-sec:menus}
\subsection{The seed sequence}\label{p4-sec:menu-seeds}
The construction uses
\[
 \begin{gathered}
 b_0=1,\qquad b_{j+1}=\left\lfloor\frac{107b_j+94}{50}\right\rfloor,\\
 G_j=\{h\in\mathbb Z:\lceil b_j/2\rceil\le h\le
 \lfloor107b_j/50\rfloor,\ \gcd(h,b_{j+2},b_{j+1})=1\}.
 \end{gathered}
\]
The first seeds are $1,4,10,23,51$. Division with remainder gives
$45\le50b_{i+1}-107b_i\le94$, so $\gcd(b_{j+2},b_{j+1})\le94$ and
$2b_i\le b_{i+1}\le4b_i$ (check $b_0=1$ separately).

\subsection{The gap menu}\label{p4-sec:menu-definition}
At center $c=b_j$, the menu $G_j$ follows the retained gaps
$g_1=b_{j+2}>g_2=b_{j+1}$.
The seed recurrence gives $g_2\ge(107/50)c+9/10$. Thus every menu
gap is smaller than $g_2$. If $j\ge1$, it is larger than the next
seed $b_{j-1}$, because $b_{j-1}<c/2\le h$.

We prove the uniform density bound
\begin{equation}\label{p4-eq:menu-2.3}
 |G_j|\ge\frac{3c}{7}.
\end{equation}
Put $g=\gcd(g_1,g_2)\le94$, and let $\omega(g)$ be the number of its
distinct prime factors. Since $2\cdot3\cdot5\cdot7>94$,
$\omega(g)\le3$ and
\[
 \frac{\varphi(g)}g
 =\prod_{p\mid g}\left(1-\frac1p\right)\ge\frac4{15}.
\]
In any interval of $N$ consecutive integers, the inclusion--exclusion principle gives
at least $N\varphi(g)/g-2^{\omega(g)}$ integers coprime to $g$.
Indeed, the count of multiples of a divisor $d$ differs from $N/d$
by less than $1$, and only the $2^{\omega(g)}$ squarefree divisors
occur. The menu interval has length at least $(41/25)c-1$, so
\[
 |G_j|\ge\frac{164}{375}c-\frac{124}{15}
 =\frac{3c}{7}+\frac{23c-21700}{2625}
 \ge\frac{3c}{7}\qquad(c\ge944).
\]
The smaller seed centers have the following exact counts:
\[
\begin{array}{c|rrrrrrrr}
 c&1&4&10&23&51&111&239&513\\\hline
 \gcd(g_1,g_2)&2&1&1&3&1&1&1&1\\
 |G_j|&1&7&17&25&84&182&392&841.
\end{array}
\]
These satisfy \eqref{p4-eq:menu-2.3}, and the next seed is $1099$.
In particular $G_0=\{1\}$. With $M=7/3$, $H=107/50$ and
$B_{j,h}=S_hS_{b_{j+1}}S_{b_{j+2}}$, we have $|G_j|^{-1}\le M/c$
and $h\le Hc$. The recurrence twice gives
$g_1\le(11449/2500)c+7379/1250$, hence $g_1\le10c$ for $c\ge4$,
and $g_1=10$ at $c=1$.

\subsection{Calibration at every seed center}\label{sec:seed-calibration}
\begin{theorem}[Explicit three-pass contraction]\label{p4-thm:spectral}
For every permutation $x$ and every seed center $c=b_j$,
\begin{equation}\label{p4-eq:menu-2.4}
 \frac1{|G_j|}\sum_{h\in G_j}Q(S_hS_{b_{j+1}}S_{b_{j+2}}x)
 \le\frac1{200}Q(x)+2^{24}cF(x).
\end{equation}
\end{theorem}

At $c\ge290$ the preceding estimate gives $g_1\le(23/5)c$.
The only seed in $[239,290)$ is $239$, with $g_1=1099$.
Substitute $M=7/3$, $H=107/50$, $R=23/5$, $D=460\,000$ and $m=56$
in \eqref{p4-eq:general-spectrum-coefficients} to obtain
$\alpha<1/200$ and $\beta<2^{24}$ for every $c\ge239$.
The \proofsource{certificates/consecutive-blocks/verify_p04_spectral.py}{spectral checker}
gives both exact fractions and their margins.

The remaining seed centers satisfy $c\le111$. Here $g_1\le10c$ and
$h<3c\le333<D$, so every nonzero grid frequency has small reduced
denominator. The primitive-frequency bound~\eqref{p4-eq:spec-2.6}
and the cut identity give, for each menu gap,
\[
 Q(S_hS_{g_2}S_{g_1}x)
 \le g_1\sum_{\substack{d\mid h\\d\ge2}}d\,F(x).
\]
Since $\sum_{d\mid h,\,d\ge2}d\le h(h+1)/2\le6c^2$, it follows that
\[
 Q(S_hS_{g_2}S_{g_1}x)
 \le60c^3F(x)\le739260\,cF(x)\le2^{24}cF(x).
\]
Averaging proves Theorem~\ref{p4-thm:spectral} also at these centers.

\subsection{One recurrence for two choices of randomness}\label{p4-sec:menu-common}
Let $Z$ have any entrance law and write $X=\mathbb E Q(Z)/n$.
Average \eqref{p4-eq:menu-2.4} over $Z$ and use \eqref{p4-eq:cost-1.6}:
\begin{equation}\label{p4-eq:menu-2.5}
 \frac1{|G_j|}\sum_{h\in G_j}\frac{\mathbb E Q(B_{j,h}Z)}n
 \le\frac1{200}X+2^{24}c\sqrt X.
\end{equation}
An independent uniform gap realizes the left side in expectation.
Alternatively, the least gap attaining its minimum satisfies
\begin{equation}\label{p4-eq:menu-2.6}
 \frac{\mathbb E Q(B_{j,h}Z)}n\le\frac1{200}X+2^{24}c\sqrt X.
\end{equation}
This second choice uses only the entrance \emph{law}. Starting from a
specified input law, it fixes one table before any input is drawn.

\section{Scale budgets and predetermined gap-table construction}\label{p4-sec:scale}

\subsection{Shifted scales and one-step contraction}\label{p4-sec:scale-one-step}\label{p4-sec:scale-growth}

\begin{lemma}[Scale propagation]\label{p4-lem:scale-invariant}
Let $\alpha,\beta\ge0$, $\rho>0$, and $K>0$ satisfy
\[
 \alpha\rho^2+\frac{\beta\rho}{K}\le1.
\]
Suppose $c\le s$, $s_+\le\rho s$, $0\le X\le K^2s_+^2$, and
$X_{\mathrm{out}}\le\alpha X+\beta c\sqrt X$, with all scales positive.
Then $X_{\mathrm{out}}\le K^2s^2$. In particular, if
$\alpha\rho^2<1$, any
$K\ge\beta\rho/(1-\alpha\rho^2)$ with $K>0$ suffices.
\end{lemma}

\begin{proof}
The assumptions give
$X_{\mathrm{out}}\le(\alpha K^2\rho^2+\beta K\rho)s^2\le K^2s^2$.
\end{proof}

Put
\[
 \begin{gathered}
 r=\frac{107}{50},\qquad a=\frac{94}{57},\qquad s_j=b_j+a,\\
 \rho=r^3=\frac{1225043}{125000},\qquad
 K=19\cdot2^{24},\qquad A(v)=K^2v^2.
 \end{gathered}
\]
The recurrence gives $b_{j+1}\le rb_j+94/50$, and
$(r-1)a=94/50$. Therefore
\begin{equation}\label{p4-eq:scale-4.4}
 s_{j+1}\le r s_j,\qquad s_{j+3}\le\rho s_j.
\end{equation}

With $k=j+3$ seeds left, retain $b_{j+2},b_{j+1}$ and use center $c=b_j$.
Either gap choice of Section~\ref{p4-sec:menu-common} propagates the same
budget. Indeed, if $X\le A(s_{j+3})$, Lemma~\ref{p4-lem:scale-invariant}
with $(\alpha,\beta)=(1/200,2^{24})$, $K=19\beta$ and $c\le s_j$ gives
\begin{equation}\label{p4-eq:scale-4.1}
 X_{\mathrm{out}}\le\left(\frac{\rho^2}{200}+\frac\rho{19}\right)A(s_j)
 =\frac{59139951685131}{59375000000000}A(s_j)<A(s_j).
\end{equation}

\subsection{Construction and legality of the table}\label{p4-sec:scale-table}

Retain every seed satisfying $2b_i\le n$, and let $k_0$ be their number.
Thus
\begin{equation}\label{p4-eq:scale-4.2}
 2b_{k_0-1}\le n<2b_{k_0}.
\end{equation}
Arrange the retained seeds in decreasing order. Whenever $k\ge3$ seeds
remain, form a full block by retaining $b_{k-1}$ and $b_{k-2}$ and
replacing $b_{k-3}$ by a menu gap. For the uniform-mean witness
$\widetilde W_n$ choose a minimizing gap at each block as above.
Continue with $k-3$ seeds. The final segment contains zero, one, or two
seeds and is retained unchanged.

For a block centered at $c=b_j$, the menu satisfies
$\lceil c/2\rceil\le h\le\lfloor rc\rfloor$. Since
$b_{j+1}>rc$, its two retained gaps exceed $h$. If another seed follows,
$b_{j-1}<c/2\le h$. Thus all gap tables are strictly decreasing.
The largest gap is at most $n/2$. A nonempty final segment ends in
$b_0=1$; if the final segment is empty, the last full block has center
$b_0=1$ and menu $G_0=\{1\}$. Every resulting table is therefore legal
and sorts every input.

Each retained seed produces exactly one pass. The seed bound
$b_i\ge2^i$ yields
\begin{equation}\label{p4-eq:scale-4.3}
 2^{k_0}\le2b_{k_0-1}\le n,
 \qquad k_0\le\lfloor\log_2n\rfloor.
\end{equation}

\subsection{The scale invariant}\label{p4-sec:scale-invariant}

At the entrance with $k$ seeds remaining, the invariant is
\begin{equation}\label{p4-eq:scale-4.5}
 X\le A(s_k)=K^2s_k^2.
\end{equation}
Initially $Q(\pi)\le n^3$ for every permutation, so
$X\le n^2<4s_{k_0}^2\le K^2s_{k_0}^2$ by~\eqref{p4-eq:scale-4.2}.
Equation~\eqref{p4-eq:scale-4.1} propagates the invariant from $k$ to
$k-3$ after each full block. In particular, if $z,z'$ are its entrance
and exit states and $j=k-3$, then
\begin{equation}\label{p4-eq:scale-endpoints}
 \mathbb EF(z)\le Kn s_{j+3},\qquad
 \mathbb EF(z')\le Kn s_j.
\end{equation}
Here we used $\mathbb EF\le n\sqrt X$, proved
in~\eqref{p4-eq:cost-1.6}.

\subsection{Comparison costs at both endpoints}\label{p4-sec:scale-block-cost}

The displacement transfer bounds give
\begin{equation}\label{p4-eq:scale-endpoint-charge}
 C_h(y)\le n+F_h(y)\le n+\frac{F(y)+F(S_hy)}h.
\end{equation}
In particular, $C_1(y)\le n+F(y)$, because $F(S_1y)=0$.
For the first two passes of a full block, use
$C_g\le n+2F/g$. Monotonicity of $F$ during those passes, followed
by~\eqref{p4-eq:scale-endpoint-charge} for the third, gives
\begin{equation}\label{p4-eq:scale-block-endpoints}
 C_{\mathrm{block}}\le3n+\frac{2F(z)}{g_1}+\frac{2F(z)}{g_2}
                         +\frac{F(z)+F(z')}{h}.
\end{equation}

Since $g_1\ge r^2c$, $g_2\ge rc$, $h\ge c/2$, and
$s_{j+3}\le\rho s_j$, taking expectations gives
\[
 \mathbb E C_{\mathrm{block}}
 \le3n+2Kn\frac{c+a}{c}(r+r^2+\rho+1).
\]
For every center $c\ge23$, the average coefficient of $K$ per pass
is therefore bounded by
\begin{equation}\label{p4-eq:scale-large-cost}
 \frac23\left(1+\frac a{23}\right)(r+r^2+\rho+1)
 =\frac{615388033}{49162500}<13.
\end{equation}

For $c=b_j\in\{4,10,23\}$, bound the mean block cost by
$3(1+\gamma_cK)n$. Substituting the actual anchors and the smallest menu
gap into \eqref{p4-eq:scale-block-endpoints} gives
\[
 3\gamma_c=2s_{j+3}(1/b_{j+2}+1/b_{j+1})
            +(s_{j+3}+s_j)/\lceil c/2\rceil.
\]
For $c=1$ the word is $(10,4,1)$, so $\gamma_1=17s_3/30$ by the
terminal bound $n+F$. The one- and two-seed remainders $(1)$ and
$(4,1)$ cost at most $(1+\tau_1K)n$ and $2(1+\tau_2K)n$ respectively,
where $\tau_1=s_1$, $\tau_2=3s_2/4$.

\paragraph{Terminal groups and total cost.}\label{p4-sec:scale-final}\label{p4-sec:scale-cost}
For $k_0\ge4$, group the last four, five or six passes according as
$k_0\bmod3$ is $1,2$ or $0$. Their average coefficients of $K$ are
\[
 \frac{3\gamma_4+\tau_1}{4}=\frac{654271}{52440},\qquad
 \frac{3\gamma_{10}+2\tau_2}{5}=\frac{3780757}{334305},\qquad
 \frac{\gamma_{23}+\gamma_1}{2}=\frac{4183235}{322677}.
\]
All three are below $13$, as are the earlier block coefficients by
\eqref{p4-eq:scale-large-cost}. The
\proofsource{certificates/consecutive-blocks/verify_p04_assembly.py}{rational checker} reproduces
these values. If $k_0\le3$, then $n<2b_3=46$ and each pass costs at most
$23n\le(1+13K)n$. Thus in every case
\begin{equation}\label{p4-eq:scale-total}
 \mathbb E C_{\widetilde W_n}\le(1+13K)nk_0
 \le(1+247\cdot2^{24})n\log_2n <2^{32}n\log_2n .
\end{equation}

\subsection{Optimality of the uniform mean}\label{p4-sec:entropy}\label{p4-sec:minimum}
For a fixed legal table $w$, the transcripts distinguish all $n!$ rank
permutations and form a binary prefix code. The noiseless coding bound
\cite[Theorem~9]{Shannon48} gives
\begin{equation}\label{p4-eq:entropy-5.2}
 \mu_n(w)\ge\log_2(n!)\ge\tfrac12n\log_2n,
\end{equation}
where $(n!)^2=\prod_{i=1}^n i(n+1-i)\ge n^n$.
The $2^{n-2}$ legal tables form a finite set. Its minimum and the witness
in \eqref{p4-eq:scale-total} establish Theorem~\ref{p4-thm:opt}.

\section{Randomized tables and prescribed input distributions}
\label{p4-sec:distributional-extension}

\begin{theorem}[A random table for every fixed input]
\label{p4-thm:random-table-every-input}
For each integer $n\ge2$, there is a distribution $\mathcal D_n$ on legal
gap tables such that every table in its support has at most
$\lfloor\log_2 n\rfloor$ passes and sorts every input. The distribution
depends only on $n$. For every fixed permutation $\pi\in S_n$,
\begin{equation}\label{p4-eq:random-table-every-input}
 \mathbb E_{W\sim\mathcal D_n} C_W(\pi)
 \le 2^{32}n\log_2n.
\end{equation}
The whole table may be sampled before the input is read.
\end{theorem}

\begin{proof}
Sample the menu gaps independently and uniformly in the legal tables of
Section~\ref{p4-sec:scale-table}. From any fixed input, \eqref{p4-eq:menu-2.5} gives
\begin{equation}\label{p4-eq:random-prefix-recurrence}
 X_{\mathrm{out}}\le X/200+2^{24}c\sqrt X,\qquad X=\mathbb E_W Q(Z)/n.
\end{equation}
The endpoint budgets of Section~\ref{p4-sec:scale} apply. Its third-pass
charge uses the deterministic lower bound on $h$, allowing the exit state
to depend on $h$. With $p=\lfloor\log_2n\rfloor$ we obtain
\begin{equation}\label{p4-eq:random-integer-budget}
 \mathbb E_W C_W(\pi)\le(1+247\cdot2^{24})nk_0\le2^{32}np .
\end{equation}
\end{proof}

\begin{proposition}[Exact sampling of the table]\label{p4-prop:sampler}
The distribution $\mathcal D_n$ can be sampled before the input is read
using an expected $O(\log n)$ exact uniform-integer draws and an
expected $O(\log n)$ arithmetic operations on $O(\log n)$-bit integers.
An implementation from independent unbiased bits uses an expected
$O((\log n)^2)$ random bits.
\end{proposition}

\begin{proof}
Generate seeds until $2b_{k_0}>n$. In each of the $O(\log n)$ blocks,
draw uniformly from $[\lceil c/2\rceil,\lfloor107c/50\rfloor]$ until
$\gcd(h,g_1,g_2)=1$. At least $3c/7$ of at most $107c/50$ candidates
qualify, so each independent proposal succeeds with probability above $1/5$.
For $t=50g_1-107g_2\in[45,94]$ the common divisor of the anchors is
$\gcd(t,g_1\bmod t,g_2\bmod t)$. Computing it once per block leaves one
remainder and a bounded-integer gcd per proposal. To sample an interval
of length $L>1$, draw $\lceil\log_2 L\rceil$ fair bits and reject values
at least $L$. Acceptance exceeds $1/2$, giving $O(\log n)$ expected bits
per draw. For $L=1$ the unique value is known.
\end{proof}

\begin{corollary}[Polynomial-time randomized table selection]
\label{p4-cor:constructive-table}
For $n\ge2$ and $0<\delta<1$, a randomized algorithm with running time
bounded by a polynomial in $n$ and $\log(1/\delta)$ outputs a legal
table $W$ with at most $\lfloor\log_2n\rfloor$ passes such that
\[
 \mathbb P\{\mu_n(W)\le2^{34}n\log_2n\}\ge1-\delta.
\]
Given $n$ and $q=\lceil\log_2(1/\delta)\rceil$, the procedure tests $r=q+2$
candidates on the same $O(1+(1+n/\lfloor\log_2 n\rfloor)(q+\log r))$
uniform permutations, with at most $r$ table evaluations per permutation.
\end{corollary}

\begin{proof}
Put $p=\lfloor\log_2n\rfloor$, $A=2^{32}np$,
$B=n(n-1)/2+np$, and $\ell=q+2+\lceil\log_2r\rceil$.
First draw $r$ independent tables exactly. By \eqref{p4-eq:random-integer-budget}
and Markov's inequality, the chance that none has mean $\mu_n(W)\le2A$
is at most $2^{-r}$. Independently draw $m=\lceil8B\ell/A\rceil$
uniform permutations and return the table of least empirical mean, breaking
ties by index. Only integer sums are compared.

Condition on the candidate tables. For each table, let $\mu$ be its mean
cost on a uniform permutation and $\widehat\mu$ its mean on the shared
test inputs. Each normalized test cost
$Y=C/B$ lies in $[0,1]$ by \eqref{p4-eq:validation-budget}. Convexity gives
$\mathbb E e^{sY}\le\exp((e^s-1)\mu/B)$ for either sign of $s$. Applying
Markov to the product over the $m$ independent inputs, with
$s=\pm\log(4/3)$ (natural logarithm), gives
\[
 \Pr(\widehat\mu>3A)\le e^{-mA/(8B)}\quad(\mu\le2A),\qquad
 \Pr(\widehat\mu\le3A)\le e^{-mA/(8B)}\quad(\mu>4A).
\]
Indeed $3\log(4/3)-2/3$ and $1-3\log(4/3)$ both exceed $1/8$.
A union bound costs at most $re^{-\ell}\le2^{-q-2}$, even with the same
test inputs for every candidate. Outside these two failure events the
winner has mean at most $4A$.

For a deterministic time cap, generate each test permutation by successive
uniform choices among the remaining ranks. An exact interval proposal from
fair bits succeeds with probability at least $1/2$; including the menu gcd
test gives success probability at least $1/10$. There are at most
$J=rp+m(n-1)$ sampling tasks. Cap each at
$T=10(q+2+\lceil\log_2J\rceil)$ proposals and return $(1)$ on exhaustion.
Coupling to the uncapped draws costs at most $J(9/10)^T\le2^{-q-2}$.
The three failure bounds sum to at most $\delta$. The $rm$ trial sorts,
$JT$ proposals and integer score sums all have polynomial bit cost in $n,q$.
\end{proof}

\begin{corollary}[A fixed table for a prescribed distribution]
\label{p4-cor:arbitrary-input-distribution}
For $n\ge2$ and any prescribed law $\rho$ on $S_n$, there is a legal
deterministic table $W_{n,\rho}$ with at most $\lfloor\log_2n\rfloor$ passes
and $\mathbb E_{\pi\sim\rho}C_{W_{n,\rho}}(\pi)\le2^{32}n\log_2n$.
\end{corollary}

\begin{proof}
Average \eqref{p4-eq:random-integer-budget} over an independent
$\pi\sim\rho$. Some table attains at most this average.
\end{proof}

\end{document}